\pdfoutput=1
\documentclass[conference,a4paper]{IEEEtran}
\IEEEoverridecommandlockouts
\renewcommand{\footnoterule}{\kern-3pt \hrule width 0.4\columnwidth height 0.4pt \kern 2.6pt}
\usepackage{etoolbox}
\preto\document{\emergencystretch=2em\tolerance=800\linespread{0.948}\selectfont
\setlength{\abovedisplayskip}{6pt plus 2pt minus 2pt}
\setlength{\belowdisplayskip}{6pt plus 2pt minus 2pt}
\setlength{\abovedisplayshortskip}{3pt plus 1pt minus 1pt}
\setlength{\belowdisplayshortskip}{3pt plus 1pt minus 1pt}
\setlength{\abovecaptionskip}{4pt}
\setlength{\belowcaptionskip}{0pt}}

\usepackage{cite}
\usepackage{amsmath,amssymb,amsfonts}
\usepackage{algorithmic}
\usepackage{graphicx}
\usepackage{textcomp}
\usepackage{xcolor}
\usepackage{booktabs}
\usepackage{multirow}
\usepackage{url}
\usepackage{placeins}
\usepackage{capt-of}

\newcounter{algorithm}
\makeatletter
\newcommand{\fps@algorithm}{t}
\newcommand{\ftype@algorithm}{4}
\newcommand{\ext@algorithm}{loa}
\newcommand{\fnum@algorithm}{Algorithm~\thealgorithm}
\newenvironment{algorithm}[1][t]
  {\@float{algorithm}[#1]\hrule\vspace{2pt}}
  {\vspace{2pt}\hrule\end@float}
\makeatother

\def\BibTeX{{\rm B\kern-.05em{\sc i\kern-.025em b}\kern-.08em
    T\kern-.1667em\lower.7ex\hbox{E}\kern-.125emX}}

\newcommand{\method}{DeltaMap}

\title{\LARGE \bf DeltaMap: Learning Node-Level Decisions from Physical Feedback with Selective Tree Search for Technology Mapping}

\author{
\IEEEauthorblockN{
Shukai Liu\textsuperscript{1,2},
Peiyu Wang\textsuperscript{2},
Siyuan Xu\textsuperscript{2},
Mingxuan Yuan\textsuperscript{2},
Qimin Xu\textsuperscript{1,*}, and
Cailian Chen\textsuperscript{1}
}
\IEEEauthorblockA{\small
\textsuperscript{1}School of Automation and Intelligent Sensing, Shanghai Jiao Tong University\\
\textsuperscript{2}Huawei Noah's Ark Lab\\
Email: \{liushukai, qiminxu\}@sjtu.edu.cn\thanks{\textsuperscript{*}Corresponding author.}
}
}

\begin{document}
\raggedbottom
\maketitle
\vspace{-1.8ex}
\suppressfloats[t]

\begin{abstract}
Technology mapping typically relies on synthesis-stage area and delay
estimates, which do not consistently predict physical outcomes. Placement and routing
provide direct physical feedback, but obtaining it is costly and requires
complete mappings, making it difficult to search many coupled cut--cell decisions. We observe that
revisiting only a small fraction of a default mapper's decisions can
substantially improve placement wirelength. Motivated by this finding, we
present \method{}, which selects structurally influential AIG nodes and
learns alternative cut--cell choices from physical feedback. Circuit
structure, partial-mapping features, recent decisions, and candidate-input
geometry inform selective tree search. Terminal
returns train state values, while root visit distributions and weighted
sibling comparisons translate search outcomes into local action preferences.
With limited placement evaluations, allowing changes at only 15\% of AND
nodes reduces geometric-mean post-placement half-perimeter wirelength (HPWL)
by 9.49\% across 16 EPFL designs relative to ABC's \texttt{\&nf} mapper. On
eight IWLS'05 designs, the HPWL-selected mappings also reduce geometric-mean
routed worst negative slack (WNS) and total negative slack (TNS) violation
magnitudes by 20.33\% and 11.18\%, respectively.
\end{abstract}

\section{Introduction}
\begin{figure}[t]
  \centering
  \includegraphics[width=\columnwidth]{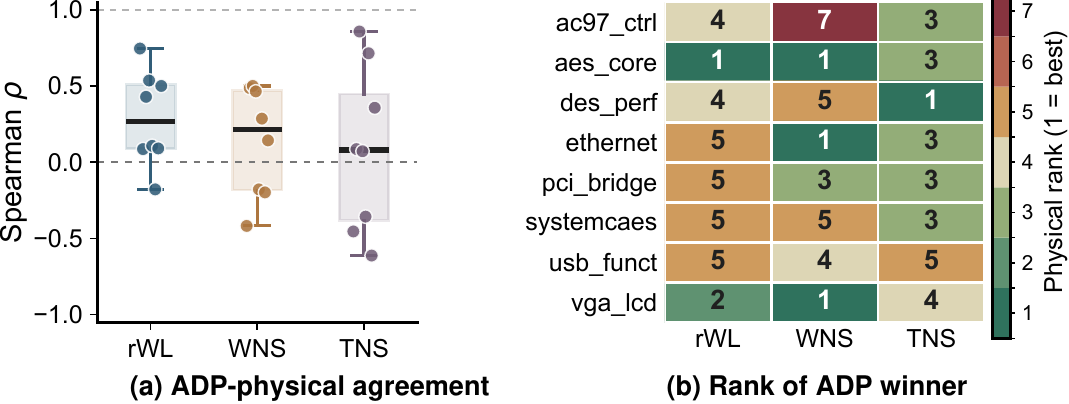}
  \caption{Lower pre-placement ADP need not imply better wirelength or timing.
  Eight IWLS'05 circuits; ranks are computed within each circuit's set of up
  to seven DRC-clean ABC mapping configurations. (a)~ADP correlates weakly
  with routed wirelength (rWL) and routed slack at the median. (b)~Physical
  rank of the lowest-ADP configuration. Physical rank 1 is best.}
  \label{fig:proxy-physical-consistency}
\end{figure}

Achieving power, performance, and area (PPA) targets requires coordination
between logic synthesis and physical design \cite{pigmap}. Technology mapping
connects these stages by translating an optimized Boolean network into the
standard-cell netlist that placement and routing realize \cite{structuralbias}.
Cut-based mappers select implementations using synthesis-stage area and delay
estimates \cite{abc}, while physical design determines cell locations and
interconnect parasitics \cite{markov2015placement}. Mapping choices change
logic coverage, sharing, and connectivity, so their physical effects extend
beyond individual cell costs. Fig.~\ref{fig:proxy-physical-consistency}
illustrates the resulting mismatch: the mapping preferred by area--delay
product (ADP) often does not provide the best wirelength or routed timing.
The rank correlations in Fig.~\ref{fig:proxy-physical-consistency}(a)
vary across circuits and physical metrics, indicating that ADP does not
consistently preserve their ordering. Fig.~\ref{fig:proxy-physical-consistency}(b)
shows the practical consequence: the lowest-ADP mapping can rank poorly
among the same candidates when judged by wirelength or timing.
Synthesis objectives alone therefore cannot reliably identify physically
favorable mappings, motivating physical feedback during implementation selection.

\begin{figure*}[!t]
\centering
\includegraphics[width=0.78\textwidth]{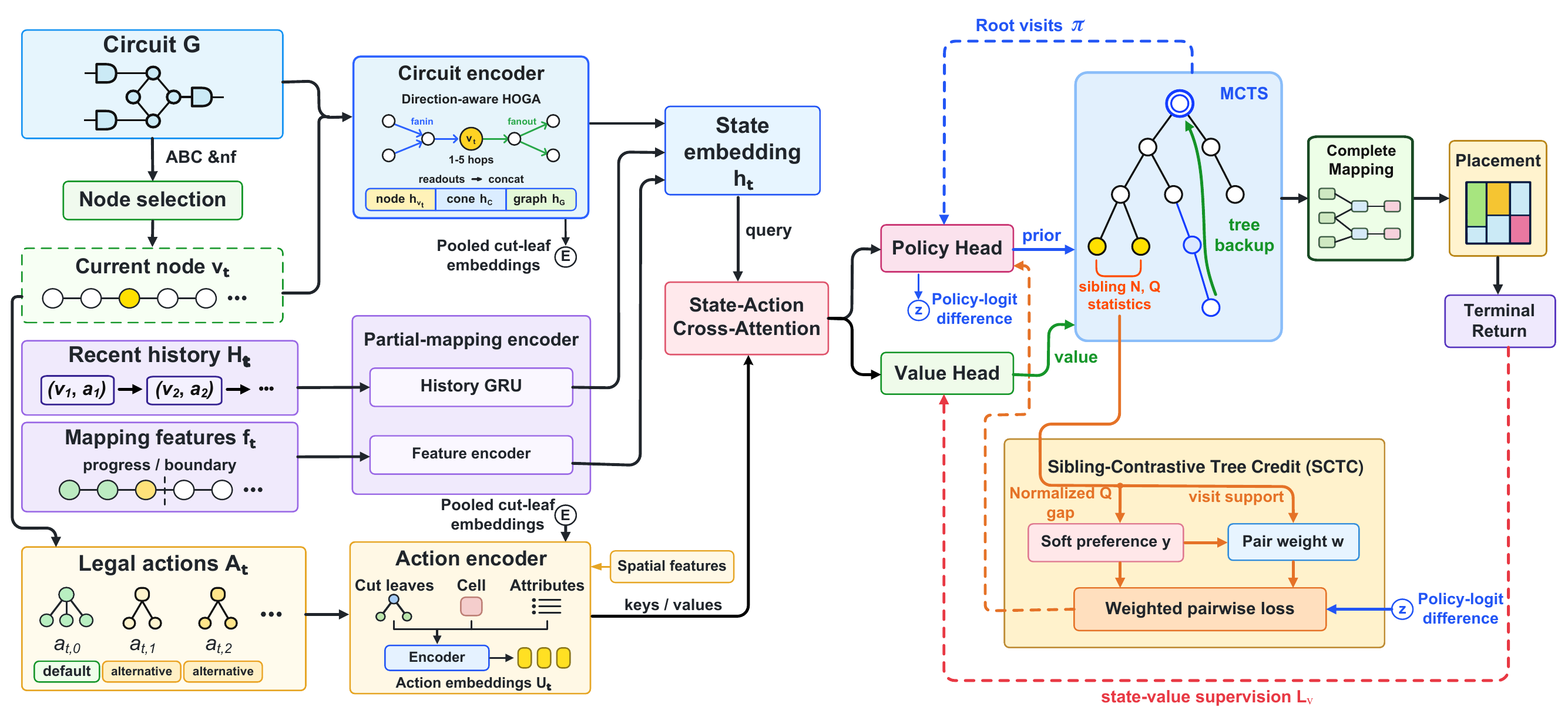}
\caption{Overview of \method{}. State and action representations guide selective tree search; terminal returns
supervise state values, while root visit distributions and SCTC turn the placement returns into
decision-level preferences. Matching circular markers
connect pooled cut-leaf embeddings ($E$) and policy-logit differences ($z$)
across the diagram. Dashed colored arrows denote training feedback.}
\label{fig:overview}
\end{figure*}

Learning-based mapping improves candidate selection, cost prediction, or
library selection \cite{slap,leap,aimap,maptune}, but synthesis-stage gains
need not translate into physical improvements. Physically aware methods
use spatial guidance \cite{lily,pigmap,pigmap2,pigmap3}. This guidance must
remain informative as earlier mapping choices change the implementations
considered later. These choices
form a large combinatorial space, while costly physical evaluation limits
how much of it can be explored. Representation is also challenging: an
implementation's suitability depends on surrounding mapping choices, and
structurally similar cuts may connect inputs with different spatial
distributions. Static circuit features alone do not capture this dependence
on implementation and geometry. Physical outcomes reflect the combined effect
of interacting mapping choices, so an overall improvement does not directly
reveal which local decisions to favor. Translating such end-to-end feedback
into decision-level guidance is therefore a credit-assignment challenge.

We present \method{}, based on the finding that changing a small subset of
mapping positions can substantially improve physical results. It reduces the
search space by selecting structurally influential nodes and a few legal
cut--cell alternatives from ABC's \texttt{\&nf}, preserving default choices.
To distinguish partial mappings, the representation module combines partial
mapping features, recent decision history, and candidate-input geometry from the
baseline placement. Policy and value heads guide selective tree search with these representations
to compare continuations. To learn from delayed feedback, terminal returns
supervise state values; root visit distributions supervise the policy, and
weighted sibling comparisons refine relative action preferences.
Our contributions are:

\begin{itemize}
  \setlength{\itemsep}{0pt}
  \item We show that selective changes at a small fraction of mapping nodes
  can substantially improve placement HPWL under a limited placement budget.
  \item We develop a representation that captures implementation dependencies
  and spatial relationships missing from static circuit features, combining
  circuit structure, partial mapping features, recent decision history, and
  candidate-input geometry.
  \item We use physical feedback to guide local action preferences:
  terminal returns train state values, and Sibling-Contrastive Tree Credit
  (SCTC) turns sibling $Q$-value gaps under a shared partial mapping into
  decision-level preferences. Two siblings differ by exactly one choice and
  share the same pre-layout context, so their gap cancels the prefix
  contribution their estimates share and leaves the marginal effect of one
  choice, at no extra sibling placement calls.
  \item With limited placement evaluations, \method{} reduces geometric-mean
  HPWL by 9.49\% over the default mapper on 16 EPFL designs and routed
  WNS/TNS magnitudes by 20.33\%/11.18\% on eight IWLS'05 designs.
\end{itemize}

\section{Background and Related Work}

\subsection{Technology Mapping}
Cut-based technology mapping represents a logic network as an And-Inverter
Graph (AIG) and considers alternative implementations at each node. A cut
defines a local logic function through leaf nodes that form its input
boundary; a $k$-feasible cut has at most $k$ leaves. Matching this function
to compatible library cells produces candidate cut--cell implementations
with different logic boundaries and costs. Mappers such as ABC's
\texttt{\&nf} use area and delay estimates to select these implementations
and construct a complete cover \cite{abc,structuralbias}.
In particular, \texttt{\&nf} generates candidate cuts by merging cuts from
fanin nodes. Its priority-cut enumeration retains a bounded set at each node,
ranked using heuristic area-flow and delay estimates, keeping candidate
generation manageable.
The choices
determine which logic is covered by each cell and which connections remain
in the mapped netlist. Selecting nodes for changes therefore determines
\emph{where} to reconsider mapping; selecting a cut--cell implementation
determines \emph{how} to realize the logic at that node.

\subsection{Physically Aware Mapping and Synthesis}
Physical guidance introduces spatial information before implementation
choices are finalized. LiLY \cite{lily} uses layout estimates, and
simultaneous approaches \cite{salek1998dsm,liu2008simultaneous} combine
mapping and placement. PigMap \cite{pigmap} and PigMap2 \cite{pigmap2}
derive guidance from primitive-gate or intermediate physical information;
PigMap3 \cite{pigmap3} updates that guidance during incremental mapping and
revisits critical-path cones after layout. All three steer each cut--cell
choice with a physical estimate available at that node rather than searching
over mapping configurations. A completed placement instead reveals the
combined effect of a decision sequence, which is the signal \method{} learns
from.

\subsection{Learning and Search in Logic Synthesis}
SLAP \cite{slap} and LEAP \cite{leap} learn cut selection, AiMap
\cite{aimap} predicts supergate delays, and MapTune \cite{maptune} selects
library subsets. FlowTune \cite{flowtune}, DRiLLS \cite{drills}, and EasySO
\cite{easyso} optimize synthesis-operator sequences, while MetaSyn
\cite{metasyn} adapts across circuits and synthesis stages
through multimodal meta-reinforcement learning. Policy--value tree search uses learned
priors and state values, with root visit distributions as policy targets
\cite{kocsis2006uct,silver2017alphagozero}. AlphaSyn \cite{alphasyn} searches
synthesis-operator sequences, and PigMap3 \cite{pigmap3} applies MCTS to the
critical-path cones of an incremental remap. Searches in this family differ
mainly in what they expand and what supervises them: PigMap3 expands local
cones as a post-layout timing repair, whereas \method{} expands the whole
design at a structurally selected subset of nodes and learns from a terminal
HPWL return, which keeps policy improvement and search inside one loop.

\section{The \method{} Framework}

\method{} formulates technology mapping as a sequential decision problem over
selected nodes, using physical feedback from completed mappings.
As shown in Fig.~\ref{fig:overview}, placing the default \texttt{\&nf} mapping
$M_0$ provides reference HPWL $H_0>0$ and fixed signal locations $\mathcal P_0$.
Structural node selection limits where mapping choices can change.
At each selected node, the representation module encodes the circuit, partial
mapping features, recent decision history, and candidate implementations with
their input geometry. Policy and value heads guide selective tree search to select a legal
cut--cell implementation and update the partial mapping. Completed mappings
undergo equivalence checking and placement. Between rounds, terminal returns,
root visit distributions, and SCTC turn placement returns into decision-level
preferences and update the network to guide further search.
The process retains the lowest-HPWL verified mapping, initialized with $M_0$,
until the placement budget is exhausted or early stopping applies.

\subsection{Selecting Mapping Nodes}
Allowing changes at every mapping node creates a large decision space that
is difficult to explore with limited placement evaluations. Since choices
at different nodes vary in their influence on the netlist, we first select
nodes with the potential to affect broader logic coverage or connectivity.
These structural indicators identify opportunities for exploration without
requiring initial physical evaluation of every alternative: a large fanin cone
offers more logic-coverage implementations, high fanout propagates one choice
to more downstream uses, and a node near a primary output directly affects
the nets reaching timing endpoints. Normalizing each term by its maximum
over AND nodes makes the three comparable. For each AND node
$v$ in $G=(\mathcal V,\mathcal E)$, the selection score is
\begin{equation}
 c(v)=\frac{|\operatorname{TFI}(v)|}{C_{\max}}
 +\frac{\operatorname{fo}(v)}{F_{\max}}
 +\left(1-\frac{d_{\mathrm{PO}}(v)}{D_{\max}}\right).
 \label{eq:node-score}
\end{equation}

Here $|\operatorname{TFI}(v)|$ is the capped fanin-cone size including $v$,
$\operatorname{fo}(v)$ is fanout, and $d_{\mathrm{PO}}(v)$ is the minimum
distance to a primary-output driver. The denominators are maxima over AND
nodes, each lower-bounded by one. The top 15\% form the selected set
$\mathcal S=(v_1,\ldots,v_T)$, visited in deterministic mapper order.
The score chooses where to search and does not predict timing criticality. Raising this ratio to 100\%
degrades quality under the same evaluation budget (\S\ref{sec:ablation}).

A mapping change replaces the mapper's current choice with another legal
implementation. At $v_t$, the \emph{default action} $a_{t,0}$ is the
choice \texttt{\&nf} would make under the current partial mapping. Together
with $n_t$ valid Boolean-compatible alternatives, it defines
\begin{equation}
 \mathcal A_t=\{a_{t,0}\}\cup\{a_{t,k}\}_{k=1}^{n_t}.
 \label{eq:sparse-actions}
\end{equation}
Unselected positions follow the mapper's default decisions. The mapping
sequence $\tau=(a_1,\ldots,a_T)$ specifies the choices at selected nodes;
only choices different from $a_{t,0}$ count as changes. Thus the 15\%
selection ratio limits where changes can be requested, not the fraction
of cells that must differ in the final netlist. No separate cap on the
number of changes is imposed.

Each committed action updates the partial mapping before the next decision.
Alternatives made invalid by earlier choices are masked. If a selected node
no longer needs a decision, only the default action remains and traversal
advances. The default action consequently depends on the current partial
mapping, whereas $M_0$ remains the fixed physical reference. This distinction
allows later choices to adapt to earlier changes while keeping all measured
improvements comparable.

\subsection{Representing the Current Mapping}
Earlier choices change a candidate's effect, while circuit topology alone
does not describe its input geometry. The same AIG node can thus require
different choices depending on previously covered logic and the spatial
distribution of candidate inputs. We therefore use the compact state
$s_t=(G,\mathcal P_0,v_t,f_t^{\mathrm{map}},\mathcal H_t,\mathcal A_t)$
in Fig.~\ref{fig:overview}. Partial mapping features $f_t^{\mathrm{map}}$
record progress, the fraction of covered logic, and overlaps of the current
cone or candidate leaves with the boundary between covered and unresolved
logic. Recent decision history $\mathcal H_t$ records non-default choices
in order, distinguishing similar coverage statistics reached through
different decisions. The state $s_t$ is a compact encoding of the tree
prefix $\tau_{1:t}$ rather than an explicit copy: $\mathcal H_t$ logs the
non-default choices and $f_t^{\mathrm{map}}$ summarizes the resulting
partial mapping.

We use HOGA \cite{hoga} to encode the AIG, attending to structural information
at different hop distances. To preserve the distinct roles of upstream logic
and downstream uses, we modify its hop-wise encoding to aggregate fanin and
fanout information separately over five hops. To capture both local structure
and the wider circuit, we further construct current-node, fanin-cone, and
graph readouts $h_{v_t},h_C,h_G$.
A feature encoder and
GRU encode $f_t^{\mathrm{map}}$ and $\mathcal H_t$; fusing these outputs with
the circuit embeddings yields $h_t^{\mathrm{state}}$.

For physical awareness without extra placement calls, uniquely located
cut-leaf drivers or ports in $\mathcal P_0$ supply coordinates normalized
by placement-region dimensions relative to its origin. Candidate features
$g(a)=[\Delta x_a,\Delta y_a,d_a,\rho_a,\chi_a]$ comprise coordinate spans,
mean Manhattan distance to the centroid, valid-location fraction, and an
indicator for at least two valid locations. Let $\bar g(a)=[\Delta x_a,\Delta y_a,d_a]$
denote the three geometric entries. Missing or ambiguous locations are
excluded; when $\chi_a=0$, $\bar g(a)$ is zeroed.
With $\chi_0=\chi_{a_{t,0}}$, the nine-dimensional input includes differences
from the default action:
\begin{equation}
 p_t(a)=[g(a),\chi_a\chi_0(\bar g(a)-\bar g(a_{t,0})),\chi_a\chi_0].
 \label{eq:spatial-relative}
\end{equation}
Locations stay fixed; these features describe input geometry, not the HPWL
of a completed mapping. To distinguish cut boundaries and matched cells,
the action encoder combines leaf embeddings, implementation attributes, and
spatial features:
\begin{equation}
 u_{t,k}=\operatorname{Enc}_{\mathrm{act}}\!\left(
 \operatorname{Pool}_{j\in L_{t,k}}h_j,\,f_{t,k},\,p_t(a_{t,k})\right).
 \label{eq:action-encoding}
\end{equation}
Here $L_{t,k}$ contains cut leaves, $h_j$ denotes the HOGA node embedding of
leaf $j$, and $f_{t,k}$ contains cell attributes and attributes relative to
the default action. State--action cross-attention
relates valid candidates to the current mapping; policy and value heads
then predict $P_\theta(a_{t,k}\mid s_t)$ and $V_\theta(s_t)$.

\subsection{Selective Search over Mapping Choices}
\label{sec:search}
Mapping choices alter logic coverage and later implementation options, so
greedily following local costs or policy scores can miss better combinations.
Yet evaluating each continuation by placement is prohibitively expensive.
We keep the MCTS paradigm, whose policy priors focus exploration and whose
value estimates compare continuations without placement calls inside the
tree \cite{silver2018alphazero}, and adapt it to mapping in two ways.
First, a tree state is the sequence of committed choices rather than a
materialized netlist: nodes are visited in a fixed order, each visit keeps
the mapper's default or takes one alternative, so a state is exactly the
choice prefix $\tau_{1:t}$ and the root is $M_0$. Branching is restricted to the selected set $\mathcal S$, and only
complete mappings are placed, at most $B$ times. Second, value estimates are anchored at a measured
reference: $M_0$ and every completed mapping carry a measured placement, while
values inside the tree are learned estimates, not placements. We call the
resulting search selective tree search. Its selection rule is PUCT,
balancing priors with accumulated value estimates:
\begin{equation}
 a^*=\arg\max_{a\in\mathcal A(s)}\left[
 Q(s,a)+c_{\mathrm{puct}}P_\theta(a\mid s)
 \frac{\sqrt{\sum_bN(s,b)}}{1+N(s,a)}\right].
 \label{eq:puct}
\end{equation}
Here $Q$ is the mean backed-up action-value estimate, $N$ the visit count,
and $c_{\mathrm{puct}}$ the exploration coefficient. Simulations maintain
independent partial mappings and legal-action masks, backing up leaf-value
predictions to update $Q$ and $N$. Normalized root visits form
$\pi_t^{\mathrm{search}}$, used to select an action before advancing to the
next selected node. Parameters remain fixed within each search round.

We evaluate complete, equivalence-verified netlists $M(\tau)$ with DREAMPlace
\cite{dreamplace}, whose GPU-accelerated analytical placement provides
wirelength feedback at a practical cost for repeated search rounds.
To compare outcomes across circuits, the terminal return measures relative
HPWL improvement over the baseline:
\begin{equation}
 R(\tau)=\alpha_R\frac{H_0-H(M(\tau))}{H_0},\qquad \alpha_R>0.
 \label{eq:reward}
\end{equation}
Returns and search records train the network between rounds, linking measured
outcomes to subsequent search. The best mapping is selected by measured HPWL.
Algorithm~\ref{alg:deltamap} summarizes adaptation from pretrained parameters
$\theta_0$.

\begin{algorithm}[t]
\caption{\method{} for one circuit}
\label{alg:deltamap}
\setlength{\baselineskip}{11.25pt}
\begin{algorithmic}[1]
\REQUIRE AIG $G$, library $L$, initial $\theta_0$, budget $B$
\ENSURE Best verified mapping $M_{\mathrm{best}}$
\STATE $M_0\gets\mathrm{DefaultMap}(G,L)$
\STATE $(H_0,\mathcal P_0)\gets\mathrm{Place}(M_0)$; $M_{\mathrm{best}}\gets M_0$
\STATE $\mathcal S\gets\mathrm{SelectNodes}(G)$; $\theta\gets\theta_0$; $\mathcal D\gets\emptyset$
\WHILE{budget remains and no early stop}
\STATE $\mathcal T\gets\mathrm{Search}(G,L,\mathcal S,\mathcal P_0;\theta)$
\FOR{each sequence and search record $(\tau,Z)\in\mathcal T$}
\STATE $M\gets\mathrm{Materialize}(\tau)$
\STATE $H(M)\gets\mathrm{VerifyEvaluate}(M,B)$
\IF{$H(M)$ is valid}
\STATE $M_{\mathrm{best}}\gets\arg\min_{M'\in\{M_{\mathrm{best}},M\}}H(M')$
\STATE $\mathcal D\gets\mathcal D\cup\mathrm{Targets}(Z,R(\tau))$
\ENDIF
\ENDFOR
\STATE Update $\theta$ on $\mathcal D$ by Eq.~\eqref{eq:loss}, if nonempty
\ENDWHILE
\RETURN $M_{\mathrm{best}}$
\end{algorithmic}
\end{algorithm}

Table~\ref{tab:hpwl} reports the EPFL results produced by this procedure.

\begin{table*}[!t]
\centering
\caption{EPFL results: HPWL ($10^3$ placement units), cell area (library units), and post-synthesis delay (ps).}
\label{tab:hpwl}
{\setlength{\tabcolsep}{2.5pt}
\renewcommand{\arraystretch}{0.90}
\resizebox{0.90\textwidth}{!}{%
\begin{tabular}{lrrr|rrr|rrr|rrr}
\toprule
& \multicolumn{3}{c|}{\textbf{Baseline}} & \multicolumn{3}{c|}{\textbf{PigMap3}~\cite{pigmap3}} & \multicolumn{3}{c|}{\textbf{Random Search}} & \multicolumn{3}{c}{\textbf{\method{}}} \\
\cmidrule(lr){2-4}\cmidrule(lr){5-7}\cmidrule(lr){8-10}\cmidrule(lr){11-13}
Circuit & HPWL & Cell Area & Delay & HPWL & Cell Area & Delay & HPWL & Cell Area & Delay & HPWL & Cell Area & Delay \\
\midrule
adder & 14.29 & 68.44 & \underline{2557.3} & \textbf{8.92} & \textbf{50.73} & 3929.3 & 13.74 & 67.03 & 2569.6 & \underline{12.72} & \underline{66.32} & \textbf{2525.7} \\
arbiter & 306.15 & 403.11 & \textbf{915.5} & 293.74 & 478.90 & 1170.8 & \underline{280.90} & \textbf{396.59} & \underline{1139.6} & \textbf{246.83} & \underline{397.09} & 1158.6 \\
bar & 70.95 & 141.73 & \textbf{810.1} & 71.76 & 145.89 & 938.0 & \underline{67.62} & \underline{136.97} & 904.3 & \textbf{63.70} & \textbf{135.64} & \underline{882.5} \\
ctrl & 1.67 & \textbf{4.94} & \underline{114.9} & 1.65 & 5.67 & \textbf{96.6} & \underline{1.64} & \underline{5.63} & 130.8 & \textbf{1.58} & 5.80 & 128.3 \\
div & 1008.87 & \textbf{2320.84} & 67580.8 & \textbf{909.94} & 2484.60 & 79448.0 & 961.30 & 2635.38 & \underline{61600.5} & \underline{929.39} & \underline{2434.55} & \textbf{61193.1} \\
i2c & \underline{22.17} & \textbf{49.54} & 339.6 & 28.59 & 62.71 & \textbf{193.1} & \underline{22.17} & \textbf{49.54} & 339.6 & \textbf{21.13} & \underline{51.42} & \underline{236.4} \\
log2 & 1160.19 & \textbf{1417.91} & 6406.5 & 1128.91 & 1436.29 & 6528.3 & \underline{1114.41} & 1430.98 & \textbf{6354.9} & \textbf{997.33} & \underline{1421.52} & \underline{6355.1} \\
max & 46.01 & 139.88 & 4233.1 & 44.70 & 141.37 & \textbf{2849.7} & \underline{44.14} & \underline{134.08} & 3983.6 & \textbf{40.79} & \textbf{131.91} & \underline{3853.9} \\
mem\_ctrl & 1423.78 & \textbf{1842.04} & 3475.4 & 1442.27 & 2308.65 & 3736.2 & \underline{1392.19} & 1973.78 & \textbf{3206.7} & \textbf{1351.15} & \underline{1873.21} & \underline{3211.0} \\
multiplier & 495.22 & \textbf{1128.93} & 3804.9 & 615.27 & \underline{1233.92} & 4150.9 & \underline{482.25} & 1245.47 & \textbf{3090.3} & \textbf{481.24} & 1245.20 & \underline{3105.6} \\
priority & \underline{13.71} & \underline{35.39} & \underline{2041.9} & 14.97 & 43.19 & 2231.9 & \underline{13.71} & 36.40 & 2045.9 & \textbf{11.71} & \textbf{34.21} & \textbf{2006.4} \\
router & 3.65 & 8.91 & \textbf{209.3} & 3.54 & 9.10 & \underline{219.5} & \underline{3.41} & \textbf{7.97} & 279.2 & \textbf{3.11} & \underline{7.99} & 267.5 \\
sin & 187.64 & 283.71 & 3672.1 & 182.59 & \underline{272.72} & \textbf{3087.1} & \underline{176.69} & 277.44 & 3471.7 & \textbf{168.57} & \textbf{272.03} & \underline{3204.1} \\
sqrt & 511.73 & \underline{1179.51} & \underline{121535.0} & \textbf{480.04} & \textbf{1170.31} & 124457.0 & 509.90 & 1184.71 & 124990.1 & \underline{494.61} & 1192.53 & \textbf{120020.4} \\
square & 414.48 & \textbf{885.40} & 2977.4 & 416.75 & \underline{909.69} & 2803.2 & \underline{398.16} & 973.09 & \textbf{2699.9} & \textbf{357.06} & 972.52 & \underline{2703.3} \\
voter & 157.24 & \underline{575.62} & 962.3 & \textbf{143.44} & \textbf{529.36} & \textbf{905.6} & 157.24 & \underline{575.62} & 962.3 & \underline{155.83} & 579.69 & \underline{952.9} \\
\midrule
Avg. & 364.9 & \textbf{655.4} & 13852.3 & 361.7 & 705.2 & 14796.6 & \underline{352.5} & 695.7 & \underline{13610.6} & \textbf{333.5} & \underline{676.4} & \textbf{13237.8} \\
Norm. & 1.000 & \textbf{1.000} & 1.000 & 0.981 & 1.051 & \underline{0.993} & \underline{0.967} & 1.020 & 1.011 & \textbf{0.905} & \underline{1.009} & \textbf{0.972} \\
\bottomrule
\end{tabular}}}
\par\vspace{5pt}
\begin{minipage}{0.98\textwidth}
\footnotesize\raggedright Bold/underlined: best/second best; Avg.: arithmetic mean; Norm.: geometric mean of ratios to Baseline. Highlights use unrounded values; tied ranks are averaged.
\end{minipage}
\end{table*}

\subsection{Learning from Placement Feedback}
Placement calls are the bottleneck: each returns one scalar for a complete
mapping with dozens of decisions. State values absorb that scalar, but a
preference between implementations needs search statistics. A terminal return
conflates the current choice with every earlier decision, making it unsuitable
as a direct preference signal. Root visits reflect prior and exploration as
much as quality; sibling $Q$-values at one state share a partial mapping and
differ by one choice, so their gap isolates the marginal effect of that choice.
SCTC converts these gaps into decision-level preferences.

To evaluate unfinished mappings in later search, each recorded state is paired
with its sequence's terminal return. The replay pairs $\mathcal D_R$ train
the value head through
\begin{equation}
 \mathcal L_V=\mathbb E_{(s_t,R(\tau))\sim\mathcal D_R}
 \left[\operatorname{Huber}\big(V_\theta(s_t),R(\tau)\big)\right].
 \label{eq:value-loss}
\end{equation}
The target describes expected continuation quality, not additive credit
for preceding actions. For action selection, cross-entropy to the root visit
distribution $\pi_t^{\mathrm{search}}$ defines $\mathcal L_{\mathrm{visit}}$,
transferring search preferences to the policy.

While root visits already provide a search-allocation target via
$\mathcal L_{\mathrm{visit}}$, they combine value estimates with policy
priors and exploration bonuses. SCTC adds a complementary pairwise preference
target directly from the $Q$-value gap between the taken action and a sibling
at the same state, reusing search statistics already produced without extra
sibling placement calls.

Call a pair of sufficiently visited actions $a_t$ and $b\ne a_t$ \emph{supported};
for such a pair, write $N_t(a)=N(s_t,a)$ and $Q_t(a)=Q(s_t,a)$. These values derive from learned
leaf evaluations and tree backup, not direct sibling placements. To make
comparisons consistent across roots, normalize their gap by the population
standard deviation $\sigma_{Q,t}$ of supported root-action estimates.
A soft preference and training weight follow:
\begin{equation}
\begin{aligned}
 \Delta_{t,b}&=\operatorname{clip}\!\left(
 \frac{Q_t(a_t)-Q_t(b)}{\sigma_{Q,t}+\epsilon},-c,c\right),\\
 y_{t,b}&=\operatorname{sig}(\Delta_{t,b}/T_Q),\\
 w_{t,b}&=\frac{n_{t,b}}{n_{t,b}+\kappa}\;2|y_{t,b}-\tfrac12|.
\end{aligned}
 \label{eq:sctc-stats}
\end{equation}
Here $n_{t,b}=N_t(a_t)+N_t(b)$, $\operatorname{sig}$ is the sigmoid,
$\epsilon,c,T_Q>0$, and $\kappa\ge0$.
Targets above $1/2$ favor $a_t$; those below favor $b$. The weight downplays
poorly visited or nearly indifferent comparisons so that noisy search
estimates do not dominate policy updates.

The policy learns this relative preference through its logit difference
$z_{t,b}=\ell_\theta(s_t,a_t)-\ell_\theta(s_t,b)$:
\begin{equation}
 \mathcal L_{\mathrm{SCTC}}=
 \frac{\sum_{t,b}w_{t,b}\,
 \operatorname{BCE}_{\mathrm{logit}}(z_{t,b},y_{t,b})}
 {\max\!\left(\sum_{t,b}w_{t,b},\epsilon_w\right)}.
 \label{eq:sctc-loss}
\end{equation}
Here $\operatorname{BCE}_{\mathrm{logit}}$ is binary cross-entropy on logits.
Only supported pairs contribute, with $\epsilon_w=10^{-8}$ and zero loss
when all weights vanish. Normalization controls relative pair contributions.
Combining state-value learning with both policy signals gives
\begin{equation}
 \mathcal L=\lambda_V\mathcal L_V+\mathcal L_{\mathrm{visit}}
 +\eta\mathcal L_{\mathrm{SCTC}}+\lambda_{\mathrm{reg}}\lVert\theta\rVert_2^2,
 \label{eq:loss}
\end{equation}
with nonnegative coefficients and fixed search targets during training.
The losses jointly update the representation module and prediction heads.
Shared pretraining uses training circuits and default actions for initial
policy supervision. During circuit adaptation, search and placement generate
new supervision before each update, allowing subsequent rounds to benefit
from both measured returns and comparisons among explored actions.

\section{Experimental Evaluation}

\subsection{Experimental Setup}
\textbf{Benchmarks and datasets.}
We test 16 combinational EPFL circuits \cite{epfl} and eight IWLS'05 circuits \cite{iwls05}.
Pretraining uses 48 training and 12 validation designs from
OpenABC-D/OpenLS-DGF \cite{openabcd,openlsdgf}, ISCAS/ITC
\cite{iscasitcbenchmarks}, and RTL collections from OpenCores
\cite{opencores}, OpenROAD-flow-scripts \cite{openroadflowscripts},
and CircuitNet 3.0 \cite{circuitnet3}.
Splits group designs by provenance and exclude test-related sources;
four structurally distinct, equivalence-checked AIG variants per design,
generated after splitting, yield 192 training and 48 validation AIGs.
Pretraining combines value, root-visit, and SCTC objectives, with labels
generated by DREAMPlace placements using seed 42.

\textbf{Evaluation protocol.}
Using ASAP7 \cite{asap7}, identical input AIGs, and ABC preprocessing, we
compare Baseline (ABC \texttt{\&nf}), PigMap3 \cite{pigmap3}, Random Search,
and \method{}.
For a controlled comparison, we run the public PigMap3 release with its
default configuration under the identical preprocessing and physical
evaluation flow used by all methods: identical input AIGs, ABC
\texttt{\&nf} with the same library, ASAP7, and DREAMPlace seed 42.
DREAMPlace \cite{dreamplace} measures HPWL with seed 42. EPFL also reports mapped area and post-synthesis delay.
For IWLS'05, the HPWL-selected mapping undergoes sequential-boundary restoration
and OpenROAD placement, clock-tree synthesis, routing, parasitic extraction,
and timing analysis under common per-circuit constraints; routed timing does
not guide selection. Netlists pass equivalence checks; routed results must
be DRC-clean. Random Search shares \method{}'s legal actions but receives
64 placement calls per circuit, eight times \method{}'s 8 online calls to
provide a generous online evaluation budget that accounts for offline
pretraining. Both count baseline and failed calls, exclude
cache hits, and retain the best HPWL; Random Search samples uniformly.
\method{} may stop after five
consecutive rounds without new evaluable candidates. MCTS uses 64 simulations
per root, $c_{\mathrm{puct}}=2.0$, and at most five non-default alternatives
per node. SCTC uses reward scale $\alpha_R=10$, clip bound $c=4$,
temperature $T_Q=1$, $\kappa=8$, and a minimum of two visits for supported
pairs; the value loss is Huber (threshold $\delta=1$) with weight $\lambda_V=1$.
Training uses two Intel Xeon Silver 4310 CPUs and four NVIDIA
A800 80\,GB GPUs.

\begin{table*}[!t]
\centering
\caption{Routed IWLS'05 results: WNS in ps, TNS in ns, and rWL in $10^3\,\mu\mathrm{m}$.}
\label{tab:timing}
{\setlength{\tabcolsep}{2.0pt}
\renewcommand{\arraystretch}{0.88}
\resizebox{0.90\textwidth}{!}{%
\begin{tabular}{l|l|*{8}{r}|rr}
\toprule
Method & Metric & ac97\_ctrl & aes\_core & des\_perf & ethernet & pci\_bridge & systemcaes & usb\_funct & vga\_lcd & Norm. $\downarrow$ & Avg. Rank $\downarrow$ \\
\midrule
\multirow{3}{*}{Baseline}
& WNS $\uparrow$ & -270.50 & -674.50 & -807.60 & -1369.10 & \textbf{-453.50} & -628.40 & -682.00 & -1500.10 & 1.000 & 3.13 \\
& TNS $\uparrow$ & -110.90 & -56.46 & -317.29 & -6585.17 & \textbf{-316.52} & -129.28 & -540.72 & -8753.40 & 1.000 & 3.00 \\
& rWL $\downarrow$ & 32.00 & 49.86 & 59.58 & 179.80 & \underline{60.60} & \underline{32.03} & 41.47 & 291.06 & 1.000 & 2.88 \\
\midrule
\multirow{3}{*}{PigMap3~\cite{pigmap3}}
& WNS $\uparrow$ & -334.10 & \textbf{-368.90} & \textbf{-361.30} & \underline{-1268.00} & -603.60 & \underline{-606.00} & \textbf{-565.60} & \textbf{-1450.90} & \underline{0.856} & \underline{2.00} \\
& TNS $\uparrow$ & -181.70 & \textbf{-38.29} & \textbf{-81.77} & \underline{-6500.02} & \underline{-318.44} & -167.46 & \textbf{-461.46} & -10908.12 & \underline{0.889} & \underline{2.38} \\
& rWL $\downarrow$ & 41.82 & 53.07 & \textbf{46.51} & 232.98 & 72.21 & 37.64 & 55.22 & 413.97 & 1.179 & 3.63 \\
\midrule
\multirow{3}{*}{Random Search}
& WNS $\uparrow$ & \underline{-239.80} & -691.50 & -795.00 & -1406.80 & \underline{-473.70} & -610.60 & -583.60 & -1628.50 & 0.982 & 3.13 \\
& TNS $\uparrow$ & \underline{-94.38} & -60.85 & -296.69 & -6701.33 & -362.81 & \underline{-120.18} & \underline{-484.58} & \underline{-8730.86} & 0.977 & 2.75 \\
& rWL $\downarrow$ & \underline{31.65} & \underline{49.78} & 58.37 & \underline{179.34} & 61.13 & 32.04 & \underline{40.97} & \underline{290.96} & \underline{0.995} & \underline{2.38} \\
\midrule
\multirow{3}{*}{\method{}}
& WNS $\uparrow$ & \textbf{-201.10} & \underline{-446.70} & \underline{-554.20} & \textbf{-1078.40} & -474.50 & \textbf{-435.10} & \underline{-581.70} & \underline{-1480.80} & \textbf{0.797} & \textbf{1.75} \\
& TNS $\uparrow$ & \textbf{-93.02} & \underline{-53.29} & \underline{-231.66} & \textbf{-5827.45} & -376.88 & \textbf{-85.56} & -526.58 & \textbf{-8634.28} & \textbf{0.888} & \textbf{1.88} \\
& rWL $\downarrow$ & \textbf{31.22} & \textbf{49.25} & \underline{54.91} & \textbf{178.35} & \textbf{60.17} & \textbf{31.53} & \textbf{40.51} & \textbf{289.53} & \textbf{0.978} & \textbf{1.13} \\
\bottomrule
\end{tabular}}}
\par\vspace{5pt}
\begin{minipage}{0.98\textwidth}
\footnotesize\raggedright Bold/underlined: best/second best; Norm.: geometric mean relative to Baseline (WNS/TNS: violation magnitudes); Avg. Rank: mean rank. Highlights use unrounded values; tied ranks are averaged.
\end{minipage}
\end{table*}

\begin{table}[!t]
\centering
\caption{EPFL ablation, normalized to Baseline; lower is better.}
\label{tab:ablation}
\renewcommand{\arraystretch}{0.98}
\resizebox{0.96\columnwidth}{!}{%
\begin{tabular}{lcc}
\toprule
Variant & Normalized Best HPWL $\downarrow$ & Anytime AUC $\downarrow$ \\
\midrule
w/o Node Selection & 0.941 & 0.985 \\
AIG-Only State Encoder & 0.969 & 0.972 \\
ADP-Based Reward & 0.987 & 0.992 \\
w/o Online SCTC & 0.915 & 0.946 \\
w/o Online Updates & 0.938 & 0.947 \\
Greedy Selection & 0.979 & 0.982 \\
\midrule
\textbf{Full \method{}} & \textbf{0.905} & \textbf{0.929} \\
\bottomrule
\end{tabular}}
\end{table}


\subsection{Main Comparison}
In Table~\ref{tab:hpwl}, \method{} lowers geometric-mean HPWL by 9.49\%,
6.37\%, and 7.74\% versus Baseline, Random Search, and PigMap3, respectively.
It beats PigMap3 on 12 of 16 designs; PigMap3 leads on adder, div, sqrt, and
voter. With changes allowed at only 15\% of AND nodes, \method{} achieves lower HPWL
than Baseline and Random Search on all 16 circuits.

Relative to Baseline, \method{} increases geometric-mean area by 0.88\%
and reduces post-synthesis delay by 2.80\%; PigMap3 increases area by
5.12\% and reduces delay by 0.66\%. The largest post-synthesis delay regressions occur on router and arbiter,
and the largest area increase on ctrl.

The HPWL-selected mappings reduce geometric-mean WNS/TNS violation magnitudes
by 20.33\%/11.18\% and routed wirelength by 2.20\% over Baseline
(Table~\ref{tab:timing}). Versus PigMap3, \method{} lowers normalized routed
wirelength from 1.179 to 0.978 and WNS violation magnitude from 0.856 to
0.797; TNS ratios are nearly tied at 0.889 and 0.888. These timing gains are
indirect, since selection uses HPWL. Routed wirelength improves on all eight
designs, and WNS/TNS each improve on seven. On pci\_bridge, shorter wires
accompany worse timing, so total wirelength alone does not determine
critical-path quality.

\subsection{Ablation Study}
\label{sec:ablation}
Table~\ref{tab:ablation} tests the roles of node selection, state inputs,
reward, search, and online learning on 16 EPFL circuits under the same
8-call budget. Normalized best HPWL measures final quality; Anytime AUC
averages normalized best-so-far HPWL over the budget, carrying the final
value forward after early stopping. Lower is better for both.

Allowing decisions at all mapping positions raises normalized best HPWL from
0.905 to 0.941; restricting state representation to the AIG encoder, without
partial mapping features, recent history, or candidate-input geometry,
raises it to 0.969. Replacing the
terminal HPWL return with ADP or MCTS with
greedy selection yields 0.987 and 0.979, respectively. These results support
node selection, partial mapping inputs, physical feedback, and tree search.

The variant without online updates starts from the same checkpoint and retains
tree search, physical evaluation, and best-mapping selection. Relative
to this variant, full \method{} lowers normalized best HPWL from 0.938 to
0.905 and Anytime AUC from 0.947 to 0.929. Disabling only online SCTC, while retaining SCTC pretraining and other online
losses, raises normalized best HPWL from 0.905 to 0.915 and Anytime AUC from
0.929 to 0.946. This isolates the benefit of relative-action supervision
during adaptation; the larger AUC gap indicates that SCTC accelerates
improvement within the placement budget, not only the final ranking of tried
alternatives.

\begin{figure}[!t]
\centering
  \includegraphics[width=0.84\columnwidth]{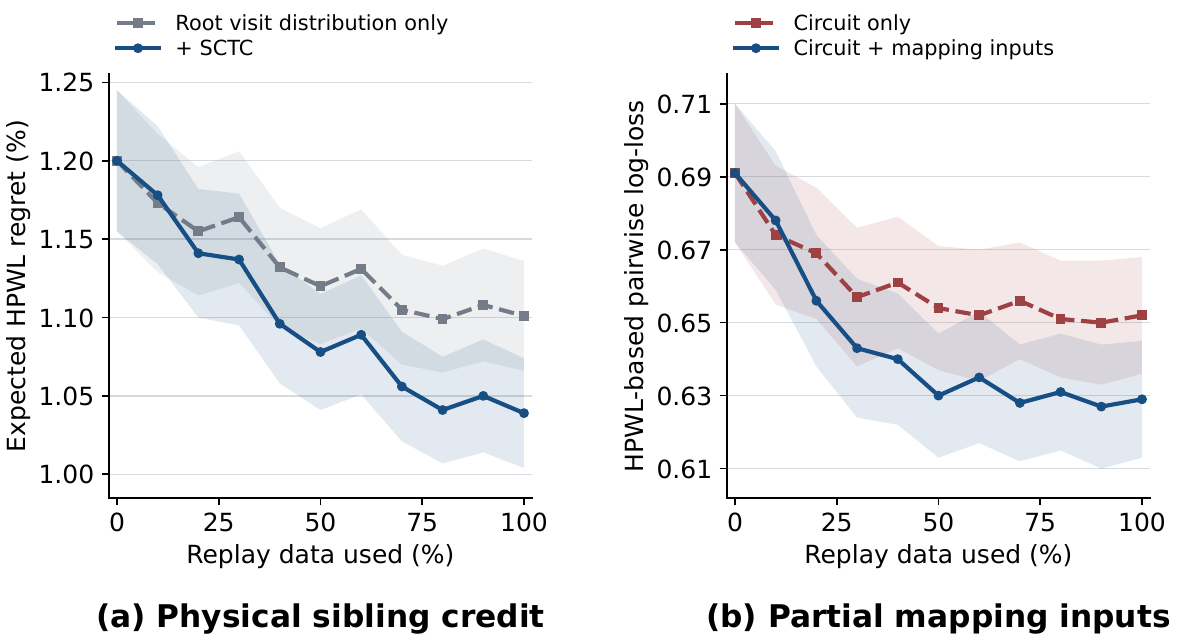}
  \caption{Offline mechanism analysis: (a) expected HPWL regret for SCTC;
  (b) HPWL-based pairwise log-loss for state representation. Lower is better.
  Shaded regions indicate $\pm$1 standard deviation.}
  \label{fig:mechanism}
\end{figure}

\subsection{Offline Mechanism Analysis}
We evaluate action preferences on fixed replay data from adder, max, i2c,
and voter, using fixed circuit embeddings, a frozen pretrained policy/value
network, and five paired seeds. At each shared partial mapping, the default mapper completes each
candidate mapping under identical placement settings.
Fig.~\ref{fig:mechanism} varies the replay data fraction independently of
the online placement budget.

Expected HPWL regret is policy-weighted HPWL excess over the best evaluated
action, divided by that action's HPWL. SCTC lowers it at larger replay
fractions (Fig.~\ref{fig:mechanism}(a)), indicating better agreement with
measured HPWL under default completion.
HPWL-based pairwise log-loss measures binary cross-entropy between preferences
predicted from policy-logit differences and physical HPWL ordering.
With SCTC fixed, adding partial mapping features, decision history, and
candidate-input geometry lowers this loss (Fig.~\ref{fig:mechanism}(b)).

\section{Conclusion}
\method{} applies selective tree search over mapping-choice sequences to
cut--cell selection, using physical feedback from completed mappings to train state
values, root visits to refine the policy, and SCTC to translate sibling
$Q$-gaps into decision-level preferences.
Restricting changes to 15\% of AND nodes yields 9.49\% geometric-mean HPWL
improvement on 16 EPFL designs and 20.33\%/11.18\% reductions in routed
WNS/TNS violation magnitudes on eight IWLS'05 designs without optimizing
timing; post-synthesis delay and
area regressions on some EPFL designs and the routed-timing regression on
pci\_bridge highlight the limitations of wirelength-only proxies when timing
or area constraints are tight.
Timing-aware node selection and tighter physical feedback are natural next
directions.

\clearpage
\FloatBarrier
\bibliographystyle{IEEEtran}
\bibliography{references}

@inproceedings{abc,
  author    = {Brayton, R. and Mishchenko, A.},
  title     = {{ABC}: An Academic Industrial-Strength Verification Tool},
  booktitle = {Proceedings of the International Conference on Computer Aided Verification (CAV)},
  year      = {2010},
  pages     = {24--40}
}

@article{structuralbias,
  author  = {Chatterjee, S. and Mishchenko, A. and Brayton, R. and Wang, X. and Kam, T.},
  title   = {Reducing Structural Bias in Technology Mapping},
  journal = {IEEE Transactions on Computer-Aided Design of Integrated Circuits and Systems},
  year    = {2006},
  volume  = {25},
  number  = {12},
  pages   = {2894--2903}
}

@inproceedings{slap,
  author    = {Lau Neto, W. and Moreira, M. T. and Li, Y. and Amar{\`u}, L. G. and Yu, C. and Gaillardon, P.-E.},
  title     = {{SLAP}: A Supervised Learning Approach for Priority Cuts Technology Mapping},
  booktitle = {Proceedings of the ACM/IEEE Design Automation Conference (DAC)},
  year      = {2021},
  pages     = {859--864}
}

@inproceedings{leap,
  author    = {Chigarapally, C. R. and Bhakkad, H. N. and Basak Chowdhury, A. and Karfa, C. and Bhattacharjee, S.},
  title     = {{LEAP}: Learning Guided Quality Cut Selection for Faster Technology Mapping},
  booktitle = {Proceedings of the IEEE/ACM International Conference on Computer-Aided Design (ICCAD)},
  year      = {2024},
  pages     = {1--6}
}

@article{flowtune,
  author  = {Lau Neto, W. and Li, Y. and Gaillardon, P.-E. and Yu, C.},
  title   = {{FlowTune}: End-to-End Automatic Logic Optimization Exploration via Domain-Specific Multi-Armed Bandit},
  journal = {IEEE Transactions on Computer-Aided Design of Integrated Circuits and Systems},
  year    = {2023},
  volume  = {42},
  number  = {6},
  pages   = {1912--1925}
}

@inproceedings{maptune,
  author    = {Liu, M. and Robinson, D. and Li, Y. and Yu, C.},
  title     = {{MapTune}: Advancing {ASIC} Technology Mapping via Reinforcement Learning Guided Library Tuning},
  booktitle = {Proceedings of the IEEE/ACM International Conference on Computer-Aided Design (ICCAD)},
  year      = {2024}
}

@inproceedings{drills,
  author    = {Hosny, A. and Hashemi, S. and Shalan, M. and Reda, S.},
  title     = {{DRiLLS}: Deep Reinforcement Learning for Logic Synthesis},
  booktitle = {Proceedings of the IEEE/ACM Asia and South Pacific Design Automation Conference (ASP-DAC)},
  year      = {2020},
  pages     = {581--586}
}

@inproceedings{alphasyn,
  author    = {Pei, Z. and Liu, F. and He, Z. and Chen, G. and Zheng, H. and Zhu, K. and Yu, B.},
  title     = {{AlphaSyn}: Logic Synthesis Optimization with Efficient Monte Carlo Tree Search},
  booktitle = {Proceedings of the IEEE/ACM International Conference on Computer-Aided Design (ICCAD)},
  year      = {2023},
  pages     = {1--9}
}

@inproceedings{easyso,
  author    = {Yuan, J. and Wang, P. and Ye, J. and Yuan, M. and Hao, J. and Yan, J.},
  title     = {{EasySO}: Exploration-Enhanced Reinforcement Learning for Logic Synthesis Sequence Optimization and a Comprehensive {RL} Environment},
  booktitle = {Proceedings of the IEEE/ACM International Conference on Computer-Aided Design (ICCAD)},
  year      = {2023},
  pages     = {1--9},
  doi       = {10.1109/ICCAD57390.2023.10323973}
}

@inproceedings{metasyn,
  author    = {Liu, S. and Liao, R. and Wang, S. and Xu, Q. and Chen, C.},
  title     = {{MetaSyn}: A Meta-Reinforcement Learning Framework with Multimodal Circuit Representation for Adaptive Logic Synthesis},
  booktitle = {Proceedings of the Design, Automation and Test in Europe Conference (DATE)},
  year      = {2026},
  pages     = {1--7},
  doi       = {10.23919/DATE69613.2026.11539367}
}

@article{silver2018alphazero,
  author  = {Silver, D. and Hubert, T. and Schrittwieser, J. and Antonoglou, I. and Lai, M. and Guez, A. and Lanctot, M. and Sifre, L. and Kumaran, D. and Graepel, T. and Lillicrap, T. and Simonyan, K. and Hassabis, D.},
  title   = {A General Reinforcement Learning Algorithm that Masters Chess, Shogi, and {Go} through Self-Play},
  journal = {Science},
  year    = {2018},
  volume  = {362},
  number  = {6419},
  pages   = {1140--1144},
  doi     = {10.1126/science.aar6404}
}

@inproceedings{iscasitcbenchmarks,
  author    = {Brglez, F. and Bryan, D. and Kozminski, K.},
  title     = {Combinational Profiles of Sequential Benchmark Circuits},
  booktitle = {Proceedings of the IEEE International Symposium on Circuits and Systems (ISCAS)},
  year      = {1989},
  pages     = {1929--1934},
  doi       = {10.1109/ISCAS.1989.100747}
}

@misc{opencores,
  author       = {{OpenCores}},
  title        = {{OpenCores}: Open Source Hardware Community},
  howpublished = {\url{https://opencores.org}},
  note         = {Accessed 2026}
}

@misc{openroadflowscripts,
  author       = {{The OpenROAD Project}},
  title        = {{OpenROAD}-Flow-Scripts},
  howpublished = {\url{https://github.com/The-OpenROAD-Project/OpenROAD-flow-scripts}},
  note         = {Accessed 2026}
}

@inproceedings{kocsis2006uct,
  author    = {Kocsis, L. and Szepesv{\'a}ri, C.},
  title     = {Bandit Based Monte-Carlo Planning},
  booktitle = {Proceedings of the European Conference on Machine Learning (ECML)},
  year      = {2006},
  pages     = {282--293}
}

@article{silver2017alphagozero,
  author  = {Silver, D. and others},
  title   = {Mastering the Game of {Go} without Human Knowledge},
  journal = {Nature},
  year    = {2017},
  volume  = {550},
  number  = {7676},
  pages   = {354--359}
}

@inproceedings{pigmap,
  author    = {Pan, H. and Lan, C. and Liu, Y. and Wang, Z. and Shang, L. and Zeng, X. and Yang, F. and Zhu, K.},
  title     = {Physically Aware Synthesis Revisited: Guiding Technology Mapping with Primitive Logic Gate Placement},
  booktitle = {Proceedings of the IEEE/ACM International Conference on Computer-Aided Design (ICCAD)},
  year      = {2024},
  pages     = {1--9},
  doi       = {10.1145/3676536.3676676}
}

@inproceedings{salek1998dsm,
  author    = {Salek, A. H. and Lou, J. and Pedram, M.},
  title     = {A {DSM} Design Flow: Putting Floorplanning, Technology Mapping, and Gate Placement Together},
  booktitle = {Proceedings of the ACM/IEEE Design Automation Conference (DAC)},
  year      = {1998},
  pages     = {128--134},
  doi       = {10.1145/277044.277072}
}

@inproceedings{liu2008simultaneous,
  author    = {Liu, Y. and Shelar, R. S. and Hu, J.},
  title     = {Delay-Optimal Simultaneous Technology Mapping and Placement with Applications to Timing Optimization},
  booktitle = {Proceedings of the IEEE/ACM International Conference on Computer-Aided Design (ICCAD)},
  year      = {2008},
  pages     = {101--106},
  doi       = {10.1109/ICCAD.2008.4681558}
}

@inproceedings{aimap,
  author    = {Liu, J. and Ni, L. and Li, X. and Zhou, M. and Chen, L. and Li, X. and Zhao, Q. and Ma, S.},
  title     = {{AiMap}: Learning to Improve Technology Mapping for {ASICs} via Delay Prediction},
  booktitle = {Proceedings of the IEEE International Conference on Computer Design (ICCD)},
  year      = {2023},
  pages     = {344--347}
}

@inproceedings{lily,
  author    = {Pedram, M. and Bhat, N. B.},
  title     = {Layout Driven Technology Mapping},
  booktitle = {Proceedings of the ACM/IEEE Design Automation Conference (DAC)},
  year      = {1991},
  pages     = {99--105},
  doi       = {10.1145/127601.127635}
}

@article{pigmap2,
  author  = {Lan, C. and Pan, H. and Wang, Z. and Zeng, X. and Yang, F. and Zhu, K.},
  title   = {{PigMap2}: A Physical Information-Guided Technology Mapping Framework},
  journal = {IEEE Transactions on Computer-Aided Design of Integrated Circuits and Systems},
  year    = {2026},
  volume  = {45},
  number  = {5},
  pages   = {2193--2207},
  doi     = {10.1109/TCAD.2025.3618931}
}

@inproceedings{pigmap3,
  author    = {Pan, H. and Lan, C. and Wang, Z. and Zeng, X. and Yang, F. and Zhu, K.},
  title     = {{PigMap3}: A Physically Aware Incremental Mapping Framework with On-the-Fly Post-Layout Critical Path Tracking},
  booktitle = {Proceedings of the Asia and South Pacific Design Automation Conference (ASP-DAC)},
  year      = {2026},
  pages     = {815--821}
}

@inproceedings{hoga,
  author    = {Deng, C. and Yue, Z. and Yu, C. and Sarar, G. and Carey, R. and Jain, R. and Zhang, Z.},
  title     = {Less Is More: Hop-Wise Graph Attention for Scalable and Generalizable Learning on Circuits},
  booktitle = {Proceedings of the ACM/IEEE Design Automation Conference (DAC)},
  year      = {2024},
  pages     = {1--6},
  doi       = {10.1145/3649329.3657386}
}

@inproceedings{dreamplace,
  author    = {Lin, Y. and Dhar, S. and Li, W. and Ren, H. and Khailany, B. and Pan, D. Z.},
  title     = {{DREAMPlace}: Deep Learning Toolkit-Enabled {GPU} Acceleration for Modern {VLSI} Placement},
  booktitle = {Proceedings of the ACM/IEEE Design Automation Conference (DAC)},
  year      = {2019},
  pages     = {1--6}
}

@article{asap7,
  author  = {Clark, L. T. and Vashishtha, V. and Shifren, L. and Gujja, A. and Sinha, S. and Cline, B. and Ramamurthya, C. and Yeric, G.},
  title   = {{ASAP7}: A 7-nm {FinFET} Predictive Process Design Kit},
  journal = {Microelectronics Journal},
  year    = {2016},
  volume  = {53},
  pages   = {105--115}
}

@inproceedings{epfl,
  author    = {Amar{\`u}, L. G. and Gaillardon, P.-E. and De Micheli, G.},
  title     = {The {EPFL} Combinational Benchmark Suite},
  booktitle = {Proceedings of the International Workshop on Logic and Synthesis (IWLS)},
  year      = {2015}
}

@article{markov2015placement,
  author  = {Markov, I. L. and Hu, J. and Kim, M.-C.},
  title   = {Progress and Challenges in {VLSI} Placement Research},
  journal = {Proceedings of the IEEE},
  year    = {2015},
  volume  = {103},
  number  = {11},
  pages   = {1985--2003},
  doi     = {10.1109/JPROC.2015.2478963}
}

@article{openabcd,
  author  = {Chowdhury, Animesh Basak and Tan, Benjamin and Karri, Ramesh and Garg, Siddharth},
  title   = {{OpenABC-D}: A Large-Scale Dataset for Machine Learning Guided Integrated Circuit Synthesis},
  journal = {arXiv preprint arXiv:2110.11292},
  year    = {2021}
}

@article{openlsdgf,
  author  = {Ni, Liwei and Wang, Rui and Liu, Miao and Meng, Xingyu and Lin, Xiaoze and Liu, Junfeng and Luo, Guojie and Chu, Zhufei and Qian, Weikang and Yang, Xiaoyan and Xie, Biwei and Li, Xingquan and Li, Huawei},
  title   = {{OpenLS-DGF}: An Adaptive Open-Source Dataset Generation Framework for Machine Learning Tasks in Logic Synthesis},
  journal = {arXiv preprint arXiv:2411.09422},
  year    = {2024}
}

@inproceedings{circuitnet3,
  author    = {Wang, Mingjun and Wen, Yihan and Lu, Yuntao and Liu, Fengrui and Zhao, Yuxiang and Han, Boyu and Mu, Jianan and Lin, Yibo and Wang, Runsheng and Yu, Bei and Li, Huawei},
  title     = {{CircuitNet 3.0}: A Multi-Modal Dataset with Task-Oriented Augmentation for {AI}-Driven Circuit Design},
  booktitle = {Proceedings of the International Conference on Learning Representations (ICLR)},
  year      = {2026}
}

@misc{iwls05,
  author       = {Albrecht, C.},
  title        = {{IWLS} 2005 Benchmarks},
  howpublished = {International Workshop on Logic and Synthesis (IWLS)},
  year         = {2005}
}

\end{document}